\AddToHook{shipout/foreground}{%
  \put(0,\dimexpr-\paperheight+0.18in\relax){%
    \makebox[\paperwidth]{%
      \parbox[b]{\textwidth}{\centering\footnotesize
        This work has been submitted to the IEEE for possible publication.
        Copyright may be transferred without notice, after which this version
        may no longer be accessible.%
      }%
    }%
  }%
}
\documentclass[lettersize,journal]{IEEEtran}
\usepackage{amsmath,amsfonts}
\usepackage{algorithmic}
\usepackage{algorithm}
\usepackage{array}
\usepackage{textcomp}
\usepackage{stfloats}
\usepackage{url}
\usepackage{verbatim}
\usepackage{graphicx}
\usepackage{placeins}
\usepackage{float}
\usepackage{cite}
\usepackage{siunitx}
\usepackage{multirow}
\input{format/acronyms}

\newcommand{\fitcolumn}[1]{\resizebox{\ifdim\width>\columnwidth\columnwidth\else\width\fi}{!}{#1}}
\newcommand{\fittext}[1]{\resizebox{\ifdim\width>\textwidth\textwidth\else\width\fi}{!}{#1}}

\newcommand{\meanstdinline}[2]{%
{\textit{M}~=~{#1},\allowbreak~\textit{SD}~=~{#2}}%
}

\begin{document}

\title{Toward Implicit Cooperation Through Driver Gaze:\\ An Exploratory Real-Traffic Study of Gaze-Based Driver Assistance}

\author{Lukas Köning, Carlotta Mathiske, Marc Maubach, Bernhard Dehlink and Klaus Bogenberger%
  \thanks{Manuscript received [TO BE FILLED]; revised [TO BE FILLED]; accepted [TO BE FILLED]. \textit{(Corresponding author: Lukas Köning)}}%
  \thanks{This work involved human subjects or animals in its research. Approval of all ethical and experimental procedures and protocols was granted by BMW's ethics committee, and performed in line with the Declaration of Helsinki.}%
  \thanks{Lukas Köning is with the Chair of Traffic Engineering and Control, Technical University of Munich, 80333 Munich, Germany and the BMW AG, 80809 Munich, Germany \textit{(e-mail: lukas.koening@tum.de)}.}%
  \thanks{Carlotta Mathiske is with the Department of Human Factors, Ulm University, 89081 Ulm, Germany and the BMW AG, 80809 Munich, Germany.}%
  \thanks{Marc Maubach and Bernhard Dehlink are with the BMW AG, 80809 Munich, Germany.}%
  \thanks{Klaus Bogenberger is with the Chair of Traffic Engineering and Control, Technical University of Munich, 80333 Munich, Germany.}%
}

% The paper headers
\markboth{IEEE Transactions on Human-Machine Systems,~Vol.~[TO BE FILLED], No.~[TO BE FILLED], December~2026}%
{K\"oning \MakeLowercase{\textit{et al.}}: Toward Implicit Cooperation Through Driver Gaze}

\maketitle

\begin{abstract}
Cooperation between human drivers and Level~2 driver assistance is largely limited to pedal and steering inputs, which inform the system only after the driver has acted. Naturally occurring gaze precedes many of these actions and could support earlier coordination between driver and system without additional driver effort. This exploratory study proposes and investigates a gaze-based cooperative driver assistance system with four gaze-based functions: lane change, deceleration at intersections where yielding may be required, acceleration adaptation, and obstacle reaction. In a real-traffic crossover study, 64 drivers experienced both this system and a baseline condition without gaze-based adaptations on an urban route. Compared with the baseline, the vehicle responses targeted by each of the four functions changed in the direction specified by the system design, indicating that the gaze-based adaptations took effect in real traffic. No changes in gaze behavior were found, and equivalence within exploratory bounds was supported for most outcomes. The gaze-based system was preferred by 73\,\% of the drivers, with higher ratings limited to originality and novelty, while trust and acceptance were equivalent and perceived cooperation was inconclusive. Hard-braking rates were descriptively similar, and safety surrogates showed no disadvantage within exploratory margins in uncritical traffic. Nearly all drivers noticed a difference, but hardly any named gaze as its cause. Gaze-based adaptations were thus feasible and preferred, motivating further evaluation of gaze as an input for implicit cooperation.
\end{abstract}

\begin{IEEEkeywords}
Advanced Driver Assistance Systems, Human-Machine Interaction, Gaze-Based Interaction, Implicit Interaction, Shared Control, Real-Vehicle Study
\end{IEEEkeywords}

\section{Introduction}
\label{sec:introduction}
\IEEEPARstart{D}{rivers} look before they act \cite{LandLee_WhereLookSteer_1994,HayhoeBallard_NaturalVision_2005,Lappi_GazeStrategies_2022}. Gaze moves to the side mirror before a lane change and toward cross-traffic before an intersection is entered. A Level~2 \ac{ADAS}, in contrast, typically receives information about the resulting intention only after the pedals or the steering wheel have been touched \cite{Hoc_HumanMachineCooperation_2000}.
Such driver inputs underlie shared control, which integrates driver and \ac{ADAS} inputs into a joint action, allowing cooperation at the action layer~\cite{Marcano_SharedControl_2020,Hoc_HumanMachineCooperation_2000}. Fully shared control, which lets drivers brake, accelerate, and steer without deactivating the \ac{ADAS}, increases driver interaction and can yield favorable user ratings~\cite{Illgner_FSLC_2024,Koening_FSLC_2026}.
In contrast, cooperation at the planning layer, where agents coordinate before acting through shared situation awareness and recognition of the other agent's intentions, requires information on the situation and driver intention~\cite{Hoc_HumanMachineCooperation_2000}. Because gaze often precedes driver actions~\cite{HayhoeBallard_NaturalVision_2005}, it could let the \ac{ADAS} adapt its assistance earlier without explicit input. Such adaptation could better align assistance with drivers' expectations without a separate command, potentially benefiting safety and driver experience.
%Such adaptation could yield more human-like vehicle behavior better matching drivers' expectations, potentially benefiting safety and driver experience.

Today, gaze is still primarily used for driver monitoring and distraction detection in \ac{ADAS}, as reflected in regulation and consumer testing~\cite{UNECE_R171_2024,EuroNCAP_Engagement_2025}, while research additionally examines gaze for intention prediction~\cite{Lappi_GazeStrategies_2022}. This focus in practice is especially relevant in Level~2 driving, where drivers remain responsible for supervising the \ac{ADAS}~\cite{SAE_J3016_2021}. Yet drivers may become inattentive, and common countermeasures such as warnings may feel punitive and reduce \ac{ADAS} usage~\cite{EuroNCAP_Engagement_2025,Bazilinskyy_AuditoryInterfaces_2015}. Cooperation offers an alternative way to foster driver engagement~\cite{Illgner_FSLC_2024,Koening_FSLC_2026}, and gaze could support it. Existing gaze-adaptive approaches have adapted displays, used gaze deliberately for maneuver confirmation, or adapted vehicle behavior based on driver distraction~\cite{Walch_DontYouSeeThem_2019,Illgner_GazeConformation_2025,Arai_EyesOffACC_2025}. However, distraction-based adaptation responds to a driver state rather than to gaze in its situational context. Furthermore, most of these studies used driving simulators, which differ from real vehicles in trust in driver assistance~\cite{Himmels_SimulatorValidity_2025} and gaze dispersion~\cite{Czaban_SimulatorValidity_2025}. Evaluation in real traffic is therefore required.

To address this gap, this paper explores implicit cooperation, in which naturally occurring driver gaze informs \ac{ADAS} reactions at the planning layer of cooperation~\cite{Schmidt_ImplicitHCI_2000}. The \ac{ADAS} recognizes situation- and intention-related information from the driver and adapts its behavior accordingly, thereby complementing rather than replacing pedal and steering inputs. To the best of the authors' knowledge, such an approach has not been evaluated in real traffic with a Level~2 \ac{ADAS} yet. As no dedicated feedback explains the cause of the \ac{ADAS} reactions, they may be difficult to interpret or anticipate, which motivates examining what drivers notice and attribute to gaze.

Four functions motivated by prior behavioral findings were examined: automated lane change, deceleration at intersections where yielding may be required, acceleration adaptation, and suppression of reactions to potential obstacles~\cite{Koening_Complexity_2026,Koening_Variance_2026,Koening_FromIntention_2026,Mathiske_Intersections_2026}. A real-traffic, within-subject study compared the \ac{GBC} with the series-production baseline \ac{ADAS}, which provided fully shared control but lacked gaze-dependent functions. The study contributes a planning-layer concept of implicit gaze-based cooperation and evidence of its effects in real traffic.

To assess the intended effects of the \ac{GBC} and their implications for drivers, this paper addresses the following research questions (RQ):
\begin{itemize}
    \item RQ1: To what extent does the \ac{GBC} produce the intended vehicle behavior changes compared with the Baseline?
    \item RQ2: Does drivers' natural gaze behavior differ between the \ac{GBC} and Baseline \ac{ADAS}?
    \item RQ3: How do drivers rate the \ac{GBC} and Baseline variants, and which do they prefer?
    \item RQ4: How do the \ac{GBC} and Baseline compare regarding safety-related outcomes in uncritical traffic?
    \item RQ5: Which behavioral differences do drivers notice, and to what extent do they attribute them to gaze?
\end{itemize}

\section{Related Work}
\label{sec:related}

\subsection{Driver Gaze as Information Source}
\label{sec:gaze}
Vision is a primary information source in driving, and gaze is allocated actively to sample what upcoming actions require~\cite{HayhoeBallard_NaturalVision_2005}. Much of this sampling is directed along the planned path, a pattern termed guiding fixation~\cite{Lappi_GazeStrategies_2022,LandLee_WhereLookSteer_1994}. Yet path-directed gaze is complemented by glances that sample other relevant information, including the near and far road, speed, cross-traffic, mirrors, the vehicle ahead, and potential hazards such as objects between parked cars~\cite{Navarro_DynamicScanPaths_2021,Kunst_GazeDriving_2025}.

Beyond individual glances, gaze distribution varies with situational task demand. One important factor influencing external task demand is traffic complexity~\cite{Fuller_TaskCapability_2000}. Higher demand has been associated with changes in gaze behavior, including increased dispersion and entropy~\cite{Halin_GazeDistraction_2025,Koening_Complexity_2026}. In real urban traffic, greater complexity was also accompanied by a lower guiding fixation rate~\cite{Koening_Complexity_2026}. Still, the complexity-related gaze effects were small in relation to differences between drivers, hence these features are better understood as population-level indicators than as precise instantaneous estimators~\cite{Koening_Variance_2026}. Among the examined gaze features, guiding fixation was the most robust indicator of task demand across drivers. At higher complexity, drivers showed more defensive driving, indirectly linking gaze to longitudinal driving behavior~\cite{Xie_DrivingWorkload_2021,Koening_Complexity_2026}. Nevertheless, real-traffic evidence remains limited.

% Changes in gaze dispersion and entropy have been associated with cognitive workload~\cite{Goodridge_GazeEntropy_2024}. In real urban traffic, greater complexity was accompanied by a lower guiding fixation rate, the most robust gaze feature across drivers, as well as more defensive driving~\cite{Koening_Complexity_2026}. A link between higher demand and defensive driving has also been reported~\cite{Xie_DrivingWorkload_2021}. The complexity-related gaze effects were small relative to differences between drivers, however, so these features are better understood as population-level indicators than as precise instantaneous estimators~\cite{Koening_Variance_2026}. Evidence linking gaze to longitudinal behavior in real traffic remains limited.

While gaze distribution reflects ongoing task demand, its temporal pattern can provide information about upcoming maneuvers. Before lane changes, mirror glances and shifts toward the target lane occur several seconds before the maneuver~\cite{Doshi_GazeDriverIntent_2009,Salvucci_LaneChangeTimeCourse_2002}. A temporal gaze cascade was also identified before urban lane changes in real traffic~\cite{Koening_FromIntention_2026}. At intersections, drivers shift their gaze toward cross-traffic on approach and back toward the trajectory when proceeding~\cite{Lemonnier_IntersectionGaze_2015}. Gaze is also more lateral when yielding than when drivers have right of way~\cite{Ringhand_IntersectionGaze_2022}. A real-traffic study likewise found a guiding-fixation dip at yielding intersections before the decision to proceed, consistent with simulator findings on maneuver confirmation~\cite{Mathiske_Intersections_2026,Illgner_ShiftGaze_2026}. % Taken together, these findings suggest that temporal gaze patterns can inform anticipation of different maneuvers, but their interpretation depends on the surrounding traffic context~\cite{Sharma_DriverGaze_2024,Ahlstrom_DriverAttention_2021}.

For gaze to inform assistance, these patterns must be considered under driving automation. A naturalistic field test found differing glance distributions between manual driving and Level~2 \ac{ADAS}~\cite{Morando_GlanceReferenceModel_2019}. At the same time, drivers continued to monitor the planned path under automation, with waypoint-tracking patterns similar to manual driving but a slightly larger look-ahead~\cite{Mole_ActiveGaze_2021}. % Together, these findings suggest that automation changes gaze behavior without eliminating path monitoring.

Taken together, gaze may provide information on the situation, upcoming actions, and driver state, including under automation. Still, population-level findings, largely based on recorded data, cannot establish reliable individual predictions or whether gaze-based cooperation is feasible in real traffic.

\subsection{Cooperation in Partially Automated Vehicles}
\label{sec:coop}
Cooperation between driver and automation can be described at three layers~\cite{Hoc_HumanMachineCooperation_2000}. The \textit{action layer} comprises direct, short-term cooperation through pedal and steering inputs, which require an explicit driver action. The \textit{planning layer} comprises shared situation awareness, common goals, and the recognition of the other agent's intentions~\cite{Flemisch_HMode_2014}. The \textit{meta layer} concerns the individualization of the \ac{ADAS} to the driver and is outside the scope of this paper~\cite{Hoc_HumanMachineCooperation_2000}.

At the action layer, shared control integrates driver and \ac{ADAS} inputs into a joint action and distinguishes shared lateral and longitudinal control. Their combination is termed fully shared control~\cite{Marcano_SharedControl_2020}. Shared lateral control is well studied~\cite{Marcano_SharedControl_2020}, but shared longitudinal control received little attention until recently \cite{Illgner_FSLC_2024,Koening_FSLC_2026}. Fully shared longitudinal control lets drivers brake and accelerate without deactivating the \ac{ADAS}. It was evaluated in a simulator~\cite{Illgner_FSLC_2024} and in real urban traffic~\cite{Koening_FSLC_2026}, and led in both to more driver interaction with the \ac{ADAS} and more favorable user ratings than the non-shared baseline. % Fully shared control is therefore established as state of the art for cooperation at the action layer and is used in the \ac{ADAS} investigated here.

At the planning layer, cooperation instead requires information about the driver's situation and intentions before an action is taken. Here, pedal and steering inputs can provide this information only after the driver has intervened~\cite{Hoc_HumanMachineCooperation_2000}, whereas gaze offers a potential input source. When naturally occurring gaze is interpreted as input, this constitutes implicit interaction: an action performed by the user that is not primarily aimed at interacting with a computerized system but is understood by the system as input~\cite{Schmidt_ImplicitHCI_2000}.

This potential of gaze is still rarely exploited in in-vehicle cooperation. A review of cooperation concepts, classified by task level and processing step, found predominantly haptic inputs and little use of gaze as an input modality~\cite{Peintner_HumanVehicleCooperation_2024}. % A systematic review of implicit in-vehicle interaction based on state and intention recognition identified a research gap at higher levels of automation~\cite{Stampf_ImplicitInteraction_2022}.
The extent to which gaze serves as input depends on the form of gaze-based interaction~\cite{Duchowski_GazeInteraction_2018}. The three relevant forms differ in whether drivers use gaze deliberately and whether the system adapts to it: In \textit{diagnostic} interaction, gaze is not used deliberately and the system does not adapt to it but analyzes it to assess driver attention, state, or intention. In \textit{active} interaction, gaze is used deliberately to select or point to objects or to confirm automated maneuvers, and the system responds to it~\cite{Illgner_GazeConformation_2025}. In contrast, in \textit{passive} interaction, the form considered here, system output or behavior is adapted to gaze that the driver does not deliberately use as input~\cite{Duchowski_GazeInteraction_2018}.%~\cite{Schmidt_ImplicitHCI_2000}.

Passive gaze-based approaches have adapted driver displays, changed longitudinal or lateral support for eyes-off states, or informed lane-keeping assistance~\cite{Walch_DontYouSeeThem_2019,Arai_EyesOffACC_2025,Dahl_IntentionAwareLKA_2023}. Most of these adaptations respond to driver state, but gaze could inform adaptation of the system's plan without a deliberate command.
%Whereas some adaptations respond to the driver's state, gaze may also provide information about the situation or an intended action. This information could support adaptation of the system's plan without requiring a deliberate command.
These approaches were mostly evaluated as concepts, offline, on a test track, or in simulators. Whether such planning-layer cooperation is feasible in real traffic therefore remains open. %In this paper, the \ac{GBC} is designed to explore this possibility by interpreting naturally occurring gaze and adapting its plan accordingly~\cite{Hoc_HumanMachineCooperation_2000,Flemisch_HMode_2014,Schmidt_ImplicitHCI_2000}.

Because no dedicated \ac{HMI} feedback is provided, vehicle motion, such as deceleration or acceleration, is the only feedback on the system's adaptation to gaze and is perceived kinesthetically. Mutual understanding, an important part of cooperation in planning~\cite{Hoc_CommonFrameOfReference_2001}, therefore depends on how intuitive and natural these reactions are. If drivers do not understand why the system reacted, their mental models, mode awareness, and trust calibration may be affected~\cite{Kraus_TrustCalibration_2020}. Whether drivers notice these adaptations and attribute them to their own behavior remains open.

\section{Gaze-Based Cooperative ADAS}
\label{sec:system}
%The \ac{GBC} adds four gaze-dependent functions to a production Level~2 \ac{ADAS} that already provides fully shared control. Here, cooperative refers to the design intent at the planning layer, not to an evaluated system property. The \ac{GBC} is compared with the same system without gaze-dependent functions (Baseline). The four functions are illustrated in Figure~\ref{fig:concept}.

\begin{figure*}[!t]
    \centering
    \includegraphics[width=\textwidth, height=\textheight, keepaspectratio]{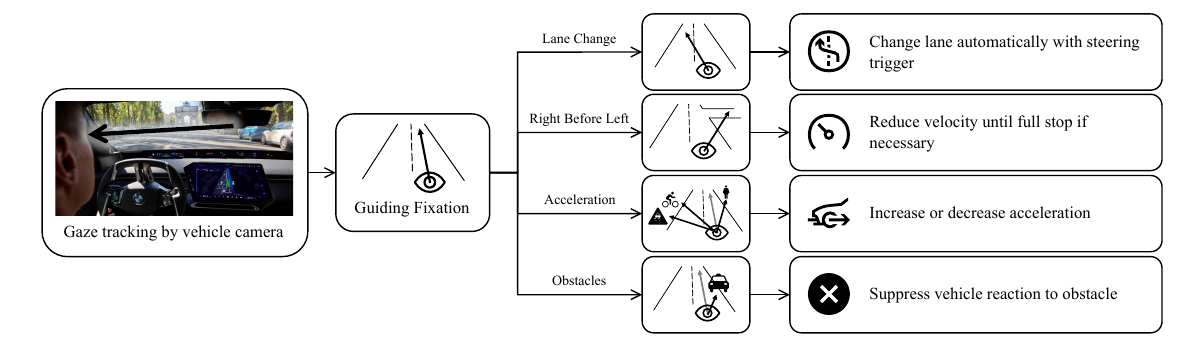}
    \caption{Gaze-based functions of the GBC: gaze trigger and resulting system reaction per function.}
    \label{fig:concept}
\end{figure*}

The \ac{GBC} incorporates the driver's gaze into vehicle behavior, not only for the evaluation of attentiveness but also as a potential indicator of intention. The four functions are illustrated in Figure~\ref{fig:concept}. % The term cooperative refers to the design intent of cooperation at the planning layer and not to an evaluated property of the system.
The \ac{GBC} is compared with the Baseline, a series-production \ac{ADAS} without gaze-dependent functions. The gaze-based functions were developed by the authors.

\subsection{Baseline}
\label{sec:baseline}
The Baseline corresponds to the series-production Level~2 driver-assistance package of BMW Neue Klasse vehicles. \Ac{ACC} and \ac{LKA} provide fully shared longitudinal and lateral control, respectively. The package also includes an urban lane-change assistant, initiated by briefly tapping the turn-signal lever without checking driver gaze, and a traffic-light assistant, which stops at red lights and resumes driving automatically.
The gaze of the driver is used only for attention monitoring and has no influence on the assistance functions or their behavior. The production vehicle received the maximum five-star Euro NCAP rating, which includes driver assistance systems~\cite{EuroNCAP_iX3_2026}.

\subsection{Gaze-Based Functions of the GBC}
\label{sec:functions}
Apart from the four gaze-dependent functions, the variants are identically parameterized. When their gaze-dependent conditions are not met, the \ac{GBC} behaves as the Baseline, except for the initial gaze-independent deceleration at \ac{RbL} intersections, where traffic approaching from the right has priority. The driver can always override system reactions with the pedals or the steering wheel. The reactions described below can be triggered only by the stated gaze conditions. No further function of the \ac{GBC} produces them, and the Baseline does not contain them. The function parameters, such as thresholds and acceleration levels, are confidential and therefore not reported. Each function is described below by its gaze trigger, system reaction, and behavioral basis.
\subsubsection{Automated Lane Change}
The driver's steering-wheel input toward the adjacent lane in combination with gaze into the adjacent lane or the side mirror triggers an automated lane change. Indicator-triggered lane changes remain available in both variants, whereas the steering-triggered initiation exists only in the \ac{GBC} and requires the gaze condition. The behavioral basis is the identified gaze cascade preceding urban lane changes~\cite{Doshi_GazeDriverIntent_2009,Salvucci_LaneChangeTimeCourse_2002,Koening_FromIntention_2026}.

\subsubsection{\ac{RbL} Deceleration}
When approaching \ac{RbL} intersections, the vehicle first decelerates slightly to 20\,km/h, independently of driver gaze. Further deceleration, if necessary to a full stop, is applied when the driver looks to the right at or beyond a defined gaze angle for a defined duration. Below 20\,km/h, further deceleration is possible only via gaze or brake pedal input. As soon as the driver looks straight ahead along the trajectory again for a sustained period, the vehicle accelerates. The Baseline does not provide a specific response to \ac{RbL} intersections. The gaze-dependent reactions are motivated by the observed gaze shift away from the trajectory at yielding intersections and back toward it before the decision to proceed~\cite{Lemonnier_IntersectionGaze_2015,Ringhand_IntersectionGaze_2022,Mathiske_Intersections_2026}. Rightward gaze is treated as a potential cue that the driver is checking for priority traffic, whereas sustained gaze toward the trajectory is treated as a potential cue of preparation to proceed.

\subsubsection{Acceleration Adaptation}
The positive acceleration in all situations depends on the amount of guiding fixations, operationalized as a rolling percentage over the last 15\,s. Three fixed acceleration levels are used, with the middle level corresponding to the Baseline. The \ac{GBC} applies lower positive acceleration than the Baseline when the percentage of guiding fixations is below the lower threshold and higher positive acceleration when the percentage is above the upper threshold. The behavioral basis is the decrease of the guiding-fixation rate with increasing traffic complexity and its association with more defensive driving~\cite{Xie_DrivingWorkload_2021,Koening_Complexity_2026,Koening_Variance_2026}.

\subsubsection{Obstacle Reaction}
The baseline's speed reduction in response to parked vehicles or delineator panels is suppressed when gaze remains on the trajectory, as the object is then treated as not relevant to the driver. If gaze is directed to the object, the Baseline reaction is retained. This follows findings that drivers allocate their attention to relevant hazards and ignore irrelevant objects when scanning the environment~\cite{Kunst_GazeDriving_2025}. Automatic emergency braking and other active safety functions remain unaffected.

% Whether these offline-derived markers support useful \ac{ADAS} reactions in real traffic is an empirical question addressed by this paper.

\section{Method}
\label{sec:method}

% \subsection{Design and Procedure}
% \label{sec:design}
The study followed a within-subject crossover design. Each participant drove both \ac{ADAS} variants once on the same route, with the order randomized and balanced (32 participants with the Baseline first, 32 with the \ac{GBC} first). A familiarization drive preceded the two drives, each followed by identical questionnaires.

\subsection{Participants}
\label{sec:participants}
In total, 65 participants were recruited. One was excluded because eye tracking was not reliably possible due to a physiological eye condition. The analyzed sample comprised 64 participants (44 male and 20 female). Age ranged from 24 to 60 years (\meanstdinline{42.4}{9.5}), the driving license was held for \meanstdinline{24.8 years}{9.2 years}, and their annual mileage was \meanstdinline{14{,}336\,km}{7{,}295\,km}. Previous experience with \ac{ADAS} was reported for \ac{ACC} by 92.2\,\%, for the \ac{LKA} by 89.1\,\%, and for the lane-change assistant by 75.0\,\%. A total of 6.3\,\% had used none of these systems. All participants were BMW employees because operating the study vehicle with specialized software on public roads required special driver training. Employees involved in \ac{ADAS} development were excluded to avoid foreknowledge effects.

Participants were informed that they would use a partially automated \ac{ADAS} for distance keeping, lane keeping, stop-and-go driving at traffic lights, and lane changes, and that they remained responsible for the vehicle at all times. They were also informed of a higher risk of system failures due to the specialized software. They were asked to use the \ac{ADAS} as much as they felt comfortable. No information about the gaze-based functions was given, and the variant was not disclosed. All participants gave informed consent.

\subsection{Study Setup}
\label{sec:instrumentation}
\begin{figure}[!t]
    \centering
    \includegraphics[width=0.4\textwidth, height=\textheight, keepaspectratio]{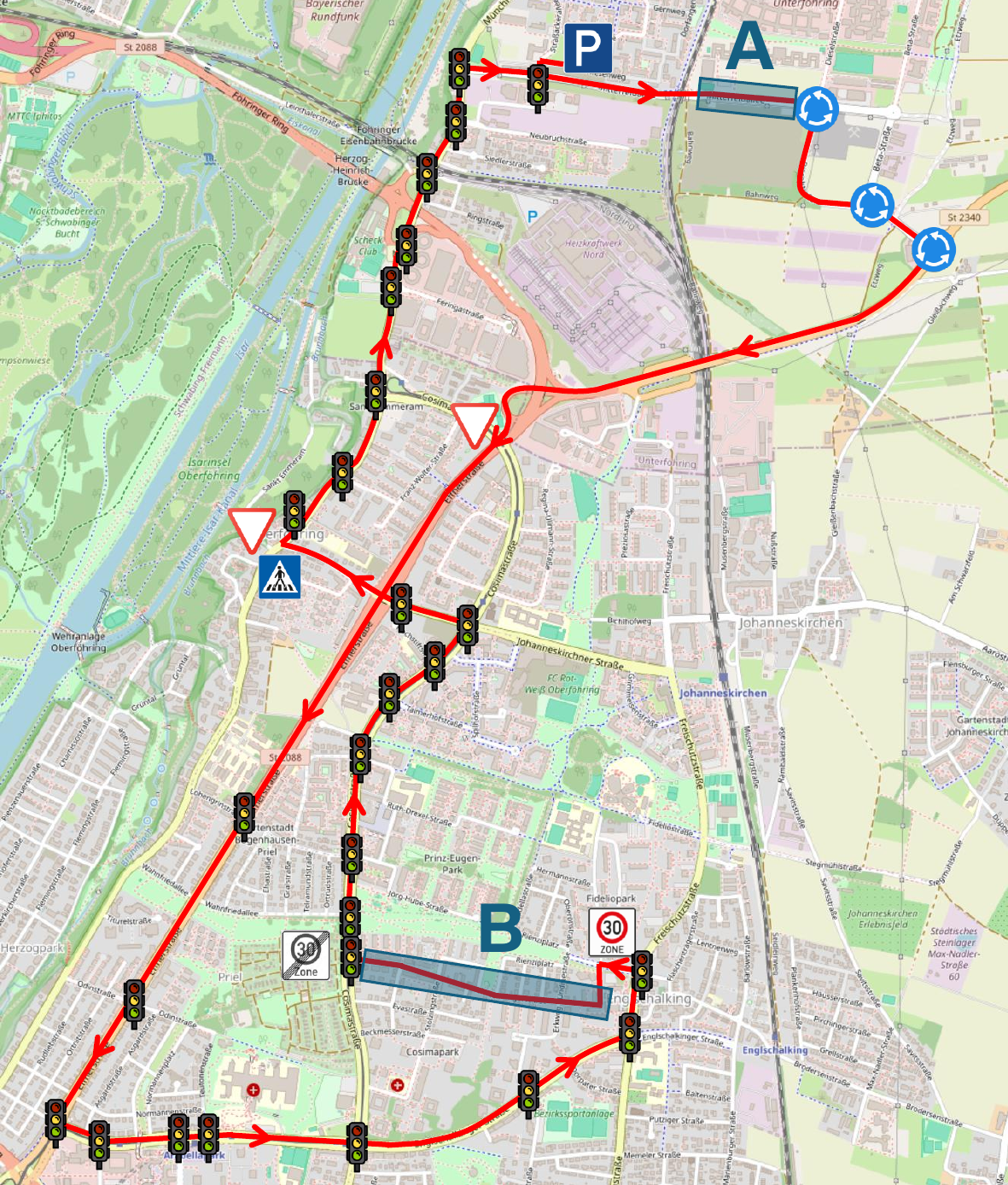}
    \caption{Route in Munich with the locations of roundabouts, traffic lights, the delineator section (A), and right-before-left intersections (B).}
    \label{fig:route}
\end{figure}

The study vehicle was a pre-series BMW iX3 50 with the production \ac{ADAS} package and specialized software enabling the two variants. The remaining vehicle systems and the \ac{HMI} were in production state. No specific \ac{HMI} indicated a reaction to the driver's gaze. A safety driver was present throughout each drive. The route led over public roads in Munich, Germany, and was 13.9\,km long, which typically took 30\,min. It comprised multilane and single-lane roads, residential streets, six \ac{RbL} intersections, three roundabouts, 27 traffic lights, and one section marked by rectangular roadwork delineator panels with red-and-white stripes (the delineator section), where the Baseline vehicle always reduced speed. Traffic varied only slightly between drives, and the weather was sunny or rainy. The route and function-relevant situations are shown in Figure~\ref{fig:route}. Gaze was measured with the \ac{DMS} integrated into the interior mirror. Its accuracy specification is confidential. Extensive vehicle data were collected from the vehicle's electronic control units. Vehicle data were recorded at 10\,Hz, while \ac{DMS} data recorded at 67\,Hz were resampled to 10\,Hz.

\subsection{Dependent Variables}
\label{sec:measures}
Situations were defined by geofences (\ac{RbL}, roundabout, traffic lights, and delineator section) or vehicle data (lane change and car following).

\subsubsection{Intended Function Effects (RQ1)}
Five endpoints were selected based on the expected vehicle responses to the gaze-dependent functions. For the \textit{lane-change endpoint}, only automated lane changes were considered. They could be initiated by the turn-signal lever in both variants and, in the \ac{GBC} only, by gaze-coupled steering input. As a proxy for steering initiation, the proportion with torque above 1.0\,Nm for at least 0.2\,s in the indicator direction during the second before indicator onset was analyzed. A higher proportion was expected under the \ac{GBC}, because steering-initiated lane changes follow the gaze cascade.
For \textit{acceleration adaptation}, the 95th percentile of launch acceleration at traffic lights and exit acceleration at roundabouts was analyzed, with higher acceleration expected under the \ac{GBC}.
The \textit{obstacle-reaction endpoint} was speed reduction in the delineator section (entry speed minus minimum speed within the geofence), with entry speed as a covariate. Because the function suppresses the reaction to delineator panels when gaze remains forward, lower speed reduction was expected under the \ac{GBC}.
At \textit{\ac{RbL} intersections}, mean longitudinal deceleration from 50\,m before the intersection to its center was analyzed while vehicle speed was below 20\,km/h and the driver did not brake. The initial deceleration to 20\,km/h is gaze-independent, and no other function decelerates the vehicle below this speed at these intersections. An \ac{ACC} response to a lead vehicle would occur only after the intersection center because of the intersection sizes. Thus, this endpoint captured further gaze-triggered deceleration. As 20\,km/h was considered too fast for yielding to traffic from the right, greater \ac{GBC} deceleration was expected when rightward gaze was detected.

Endpoint differences relative to the Baseline thus indicate function operation because these reactions can only be triggered by the gaze conditions. Activation logs were unavailable, but no function errors were noted in the drive protocol.

\subsubsection{Natural Gaze Behavior (RQ2)}
Seven contexts were analyzed: whole drive, lane change, \ac{RbL}, traffic lights, roundabouts, the GPS-defined delineator section, and car following. For each context, the \ac{GFR} was computed. Guiding fixation was defined as gaze yaw within $10^\circ$ of the guiding-fixation yaw toward the point on the trajectory at a speed-dependent look-ahead distance and at vehicle speeds of at least 1\,km/h~\cite{Lappi_GazeStrategies_2022,Koening_Complexity_2026}. The \ac{GFR} was the share of time with guiding fixation in a metric-specific window.

Seven complementary situational metrics were added. The directional gaze fraction (right gaze before \ac{RbL} entry, left gaze before roundabout entry, forward gaze at roundabout exit) was the sampling-time-weighted share of valid gaze samples with a gaze yaw of at least $15^\circ$ toward the respective side.
The mean non-guiding-fixation episode duration (delineator section, traffic-light launch, car following) was the average duration of all complete episodes with no guiding fixation, excluding episodes cut by the window boundary. The control-glance rate was the share of lane changes with at least one mirror glance in the 10\,s before maneuver onset.

\subsubsection{Driver Evaluation (RQ3)}
After each drive, participants completed an adapted \ac{UEQS}~\cite{Schrepp_UEQS_2017}, trust (LETRAS-G)~\cite{Kraus_TrustCalibration_2020}, and perceived safety~\cite{Nordhoff_PerceivedSafety_2021} questionnaire, as well as a validated single-item acceptance measure~\cite{Buchner_SIAM_2024}. The \acs{UEQS} item ``interesting'' was missing due to an implementation error. The four available pragmatic items were combined as a composite, and the three available hedonic items were analyzed individually.

Perceived cooperation was assessed after each drive with five \ac{HMII} constructs: information certainty from driver to system and vice versa, mutual dependence, perceived conflict, and perceived distribution of power~\cite{Woide_HMII_2021}. After the second drive, overall preference and five comparison questions were asked (Table~\ref{sup_tab:questions}).

\subsubsection{Safety (RQ4)}
Hard braking was defined as an episode with longitudinal acceleration at or below $-3.0\,\mathrm{m/s^2}$ for at least 0.2\,s; gaps of up to 0.5\,s were merged. Episodes starting within 100\,m of a listed traffic light were excluded because the system could strongly decelerate there to avoid crossing a red light. Safety surrogates were derived per situation: \ac{PET} in the roundabout ring (capped at 15\,s if no conflicting ring vehicle occurred), lateral clearance to parked vehicles, and minimum \ac{THW} at traffic lights and during car following. Values were averaged per person and condition, with positive differences indicating higher values under the \ac{GBC}. No surrogate was analyzed for lane changes or \ac{RbL} because too few paired situations with conflicting traffic participants occurred.

\subsubsection{Awareness (RQ5)}
Awareness was assessed after the second drive with one yes/no item on whether a difference was noticed and seven free-text prompts on the differences and their causes (Table~\ref{sup_tab:questions}). Responses were coded per function for correct recognition and explicit attribution to gaze. The prompts did not mention gaze. Coding was rule-based: ``1'' indicated explicit textual evidence and 0 indicated no such evidence. Codes were set to ``0'' when a participant reported no difference. Gaze was coded as a cause only when explicitly linked to a function. Two raters independently validated the coding and resolved disagreements through discussion.

\subsection{Statistical Analysis}
\label{sec:stats}
All analyses were implemented in Python~3.13. The significance level was set at $\alpha=.05$. Paired differences were analyzed with a $t$-test if the Shapiro--Wilk test did not reject normality and otherwise with the Wilcoxon signed-rank test. The \ac{BHFDR} procedure~\cite{Benjamini_FDR_1995} was applied separately by research question and test type (difference, equivalence, non-inferiority), and to recognition and recognition-by-condition tests across the five exploratory HMII models using RQ5 coding.

For paired comparisons, effect sizes were Cohen's $d_z$ for parametric tests and rank-biserial correlation $r_{rb}$ for non-parametric tests, independent of the equivalence bounds. For continuous RQ1 mixed-model contrasts, effects were expressed as $d_{av}$, the contrast divided by the mean of the two condition-specific standard deviations. Effect labels of negligible (n), small (s), medium (m), and large (l) used thresholds of $r_{rb}=.10/.30/.50$ and $d_{av,z}=.20/.50/.80$~\cite{Cohen_PowerPrimer_1992}.

The sample size was determined by practical constraints typical for real-vehicle human-factors studies, as the novel concept precluded reliable effect size estimates for an a-priori power calculation. It is consistent with prior Level~2 driver-assistance studies~\cite{Yang_Level2DriverBehavior_2024,Illgner_FSLC_2024,Koening_FSLC_2026}.

Equivalence was tested with \ac{TOST}~\cite{Lakens_Equivalence_2017} using bounds of $\pm0.3$ times the pooled between-participant standard deviation of both conditions ($d_{av}=0.3$) as an exploratory convention for a small-to-medium effect. This corresponds approximately to the smallest effect that the paired design with $n=64$ detects with 80\,\% power ($d_z\approx0.36$, equivalent to $d_{av}\approx0.33$ on average across outcomes). \ac{TOST} used the test of the difference analysis, with the bounds applied as a shift of the paired differences (mean or pseudomedian).
The margin for \ac{NI} was $0.3$ times the Baseline standard deviation in the favorable direction. For single-item scales (acceptance and the three \acs{UEQS} items), both margins were set to $\pm0.5$ scale points (half a response category). Paired $t$-tests were used because many tied responses preclude reliable rank-based tests.

For RQ1, all five endpoints were analyzed with restricted maximum-likelihood linear mixed models including condition, period, and a participant random intercept. Site, delineator-section entry speed, and intersection were included as fixed effects where applicable. Wald statistics tested condition contrasts (estimated contrast divided by its standard error). Event-level analyses included 384 roundabout exits, 966 traffic-light launches, 128 delineator-section passages, and 485 eligible \ac{RbL} passages (202 Baseline, 283 \ac{GBC}). Lane changes were analyzed as equally weighted participant-drive proportions across 586 events from 62 paired participants.

For RQ2, the 14 metrics were tested for differences and equivalence. For RQ3, preference proportions were tested against 50\,\% with exact binomial tests. The five \ac{HMII} constructs were compared pairwise, and all \acs{HMII} comparisons are exploratory. Exploratory maximum-likelihood linear mixed models with participant random intercepts related \acs{HMII} scores to recognition of at least one function, condition, period, and the recognition-by-condition interaction.

For RQ4, hard-braking counts and within-driver dependence were modeled using Poisson \ac{GEE}~\cite{Liang_GEE_1986} with an exchangeable working correlation, condition and period as fixed effects, and a log-distance offset. The primary analysis used the $-3.0\,\mathrm{m/s^2}$ threshold and excluded episodes starting within 100\,m of a traffic light. Because of the small number of events, rate ratios are reported with 95\,\% confidence intervals without inferential tests. Differences, equivalence, and non-inferiority of the surrogates were tested on paired participant means. Awareness proportions for RQ5 were summarized with 95\,\% Wilson intervals. % Cohen's $g$ was descriptive and was calculated from the paired person-level hard-braking indicator.

\section{Results}
\label{sec:results}

\subsection{Intended Effects of the Functions (RQ1)}
\label{sec:res_rq1}
All five function endpoints, two of them for the acceleration adaptation at traffic lights and at roundabouts, changed in the intended direction after \ac{BHFDR} correction. The endpoint results are summarized in Table~\ref{tab:rq1} (contrasts with 95\,\% CIs: Fig.~\ref{sup_fig:forest}). Period-adjusted paired tests (RQ2--RQ4) and a logistic \ac{GEE} for lane changes (odds ratio 7.1, 95\,\% CI [4.4, 11.5]) gave the same conclusions.

\begin{table*}[!htbp]
    \centering
    \caption{Intended effects per function. $n=64$ per endpoint (62 for lane changes). Effect size is interpreted as negligible (n), small (s), medium (m), or large (l); $d_{av}$ is based on model-based contrasts. Bold corrected $p$-values indicate $p<.05$.}
    \label{tab:rq1}
    \footnotesize
    \setlength{\tabcolsep}{4pt}
    \begin{tabular}{m{8.1cm}ccccr}
        \hline
        \textbf{Metric} & \textbf{\textit{M} (\textit{SD}) Baseline} & \textbf{\textit{M} (\textit{SD}) GBC} & \textbf{Effect size} & \textbf{Wald statistic} & \textbf{\textit{p}} \\
        \hline
        Lane Change: proportion of lane changes with directed torque [\%] & 28.2 (33.6) & 73.7 (24.1) & $d_{av}=+1.58$ (l) & 8.932 & \textbf{\textless\,.001} \\
        Roundabout: p95 exit acceleration [\si{\metre\per\second\squared}] & 1.564 (0.428) & 1.646 (0.447) & $d_{av}=+0.19$ (n) & 2.631 & \textbf{.009} \\
        Traffic light: p95 launch acceleration [\si{\metre\per\second\squared}] & 2.159 (0.382) & 2.340 (0.395) & $d_{av}=+0.42$ (s) & 7.655 & \textbf{\textless\,.001} \\
        Delineator section: speed reduction [\si{\kilo\metre\per\hour}] & 11.775 (4.917) & 7.508 (4.784) & $d_{av}=-0.88$ (l) & $-7.192$ & \textbf{\textless\,.001} \\
        \ac{RbL}: mean deceleration below 20 \si{\kilo\metre\per\hour}, w/o driver braking [\si{\metre\per\second\squared}] & 0.053 (0.127) & 0.225 (0.276) & $d_{av}=+0.79$ (m) & 8.191 & \textbf{\textless\,.001} \\
        \hline
    \end{tabular}
\end{table*}

\subsection{Natural Gaze Behavior (RQ2)}
\label{sec:res_rq2}
Table~\ref{tab:gaze} summarizes the difference and equivalence tests for all 14 gaze outcomes (contrasts with 95\,\% CIs: Fig.~\ref{sup_fig:forest}). No difference was significant. \Ac{TOST} supported equivalence for 10 of 14 outcomes: six of seven guiding fixation rates and four of seven complementary metrics. Equivalence was not established for lane-change guiding fixation, the control-glance rate, and two further complementary metrics.

\begin{table*}[!htbp]
    \centering
    \caption{Gaze outcomes, Baseline vs. GBC. The BH-FDR correction was applied over all 14 outcomes, separately for differences and TOST. Bold corrected $p$-values indicate $p<.05$.}
    \label{tab:gaze}
    \footnotesize
    \setlength{\tabcolsep}{4pt}
    \begin{tabular}{m{6.8cm}rcccccr}
        \hline
        \textbf{Metric} & \textbf{\textit{n}} & \textbf{\textit{M} (\textit{SD}) Baseline} & \textbf{\textit{M} (\textit{SD}) GBC} & \textbf{Effect size} & \textbf{Test statistic} & \textbf{\textit{p}} & \textbf{TOST \textit{p}} \\
        \hline
        Guiding fixation: whole drive & 64 & 0.776 (0.072) & 0.771 (0.077) & $r_{rb}=-0.225$ (s) & $W=806$ & .549 & \textbf{\textless\,.001} \\
        Guiding fixation: lane change & 62 & 0.759 (0.093) & 0.741 (0.103) & $r_{rb}=-0.290$ (s) & $W=693$ & .365 & .131 \\
        Guiding fixation: right-before-left & 64 & 0.699 (0.117) & 0.692 (0.099) & $d_z=-0.105$ (n) & $t=-0.837$ & .830 & \textbf{.011} \\
        Guiding fixation: traffic light & 64 & 0.820 (0.073) & 0.821 (0.080) & $d_z=0.046$ (n) & $t=0.366$ & .830 & \textbf{\textless\,.001} \\
        Guiding fixation: roundabout & 64 & 0.737 (0.078) & 0.733 (0.094) & $d_z=-0.063$ (n) & $t=-0.504$ & .830 & \textbf{.008} \\
        Guiding fixation: delineator section & 64 & 0.871 (0.115) & 0.865 (0.119) & $d_z=-0.063$ (n) & $t=-0.502$ & .830 & \textbf{.011} \\
        Guiding fixation: car following & 62 & 0.814 (0.101) & 0.804 (0.108) & $d_z=-0.118$ (n) & $t=-0.932$ & .830 & \textbf{.043} \\
        Delineator section: non-guiding-fixation duration [\si{\second}] & 63 & 0.572 (0.269) & 0.589 (0.272) & $d_z=0.061$ (n) & $t=0.483$ & .830 & \textbf{.043} \\
        Lane change: control-glance rate & 62 & 0.451 (0.294) & 0.540 (0.270) & $d_z=0.251$ (s) & $t=1.980$ & .365 & .536 \\
        Roundabout exit: forward-gaze fraction & 64 & 0.707 (0.109) & 0.708 (0.120) & $r_{rb}=-0.040$ (n) & $W=998$ & .830 & \textbf{.014} \\
        Roundabout entry: left-gaze fraction & 64 & 0.179 (0.118) & 0.190 (0.122) & $d_z=0.092$ (n) & $t=0.736$ & .830 & .054 \\
        \ac{RbL} approach: right-gaze fraction & 64 & 0.302 (0.110) & 0.308 (0.087) & $r_{rb}=0.125$ (s) & $W=910$ & .830 & \textbf{.011} \\
        Traffic-light launch: non-guiding-fixation duration [\si{\second}] & 64 & 0.667 (0.210) & 0.674 (0.212) & $d_z=0.027$ (n) & $t=0.216$ & .830 & \textbf{.043} \\
        Car following: non-guiding-fixation duration [\si{\second}] & 61 & 0.626 (0.183) & 0.615 (0.169) & $d_z=-0.052$ (n) & $t=-0.410$ & .830 & .074 \\
        \hline
    \end{tabular}
\end{table*}

\subsection{Driver Evaluation and Preference (RQ3)}
\label{sec:res_rq3}
Table~\ref{tab:eval} summarizes all seven questionnaire outcomes (contrasts with 95\,\% CIs: Fig.~\ref{sup_fig:forest}). Only the \ac{UEQS} originality and novelty items differed after correction, whereas the excitement item did not. Trust, acceptance, and the excitement item met \ac{TOST} equivalence. All seven outcomes met non-inferiority. For the \ac{UEQS} pragmatic composite and perceived safety, neither a difference nor equivalence was established.

\begin{table*}[!t]
    \centering
    \caption{Driver evaluation, all seven questionnaire outcomes ($n=64$ pairs). The effect size depends on the applied test. Bold corrected $p$-values indicate $p<.05$.}
    \label{tab:eval}
    \footnotesize
    \setlength{\tabcolsep}{5pt}
    \begin{tabular}{m{5.1cm}rccccccr}
        \hline
        \textbf{Metric} & \textbf{\textit{n}} & \textbf{\textit{M} (\textit{SD}) Baseline} & \textbf{\textit{M} (\textit{SD}) GBC} & \textbf{Effect size} & \textbf{Test statistic} & \textbf{\textit{p}} & \textbf{TOST \textit{p}} & \textbf{NI \textit{p}} \\
        \hline
        UEQ-S pragmatic composite & 64 & 1.773 (0.702) & 1.676 (0.835) & $r_{rb}=-0.111$ (s) & $W=589.5$ & .528 & .066 & \textbf{.038} \\
        UEQ-S: Exciting & 64 & 1.047 (1.265) & 1.250 (1.345) & $d_z=0.201$ (s) & $t=1.608$ & .169 & \textbf{.026} & \textbf{\textless\,.001} \\
        UEQ-S: Original & 64 & 0.391 (1.352) & 0.813 (1.207) & $d_z=0.401$ (s) & $t=3.211$ & \textbf{.008} & .365 & \textbf{\textless\,.001} \\
        UEQ-S: Novel & 64 & 0.922 (1.251) & 1.359 (1.200) & $d_z=0.428$ (s) & $t=3.426$ & \textbf{.007} & .365 & \textbf{\textless\,.001} \\
        Trust & 64 & 0.973 (0.510) & 0.953 (0.583) & $r_{rb}=-0.024$ (n) & $W=724.5$ & .877 & \textbf{.003} & \textbf{.001} \\
        Perceived safety & 64 & 1.188 (0.575) & 1.297 (0.501) & $r_{rb}=0.230$ (s) & $W=315.5$ & .268 & .446 & \textbf{\textless\,.001} \\
        System acceptance (single item) & 64 & 1.000 (0.591) & 1.141 (0.614) & $d_z=0.212$ (s) & $t=1.696$ & .163 & \textbf{\textless\,.001} & \textbf{\textless\,.001} \\
        \hline
    \end{tabular}
\end{table*}

The \ac{GBC} was preferred overall by 47 of 64 drivers (73.4\,\%, 95\,\% Wilson CI [61.5, 82.7], exact binomial test $p<.001$). It was selected more often in all five preference-related comparisons, with 27 to 49 of the 64 drivers giving a directional response per item. After correction, comparisons concerning driver-intention involvement, faster reaction to the environment, and more frequent speed adaptation were significant, whereas naturalness and earlier reaction to distance changes were not (Table~\ref{tab:pref}).

None of the five \ac{HMII} constructs differed between variants after correction (all corrected $p\geq.470$), and none met equivalence. Of the 64 participants, 49 explicitly recognized at least one function. Neither function recognition nor its interaction with condition was associated with \acs{HMII} scores after correction (all corrected $p\geq.179$; Tables~\ref{sup_tab:hmii} and~\ref{sup_tab:hmii_rec}).

\subsection{Safety-Related Outcomes in Uncritical Traffic (RQ4)}
\label{sec:res_rq4}
Across the 64 persons, 19 hard-braking events occurred under the Baseline and 20 under the \ac{GBC}, corresponding to 2.184 ($SD=4.079$) and 2.300 ($SD=4.122$) events per 100\,km (rate ratio 1.055, 95\,\% CI [0.554, 2.010]). With only 39 events, the interval is compatible with both a halving and a doubling of the rate. Sensitivity analyses with thresholds of \num{-2.5} and \SI{-3.5}{\metre\per\second\squared} and without the traffic-light exclusion are summarized in Table~\ref{sup_tab:hardbraking}. Their rate ratios ranged from 0.925 to 1.672 (1.231 without the traffic-light exclusion at \num{-3.0} and \SI{-3.5}{\metre\per\second\squared}), and all intervals included 1. The drive protocol recorded no safety-driver intervention in either variant.
Table~\ref{tab:safety} summarizes the four safety surrogates (contrasts with 95\,\% CIs: Fig.~\ref{sup_fig:forest}). None met \ac{TOST} equivalence, but all met non-inferiority. Lower \ac{PET} caps of 3 to 8\,s yielded no significant differences between the variants (Table~\ref{sup_tab:pet}).

\begin{table*}[!t]
    \centering
    \caption{Safety surrogates (person means). The effect size depends on the applied test. Bold corrected $p$-values indicate $p<.05$.}
    \label{tab:safety}
    \footnotesize
    \setlength{\tabcolsep}{4pt}
    \begin{tabular}{m{6.2cm}rccccrrr}
        \hline
        \textbf{Metric} & \textbf{\textit{n}} & \textbf{\textit{M} (\textit{SD}) Baseline} & \textbf{\textit{M} (\textit{SD}) GBC} & \textbf{Effect size} & \textbf{Test statistic} & \textbf{\textit{p}} & \textbf{TOST \textit{p}} & \textbf{NI \textit{p}} \\
        \hline
        Roundabout: PET in ring [\si{\second}] & 64 & 6.738 (4.578) & 7.025 (4.554) & $d_z=0.052$ (n) & $t=0.420$ & .676 & .112 & \textbf{.011} \\
        Parked vehicles: lateral clearance [\si{\metre}] & 64 & 0.983 (0.057) & 0.990 (0.059) & $d_z=0.104$ (n) & $t=0.834$ & .605 & .112 & \textbf{.010} \\
        Traffic light: minimum THW to lead vehicle [\si{\second}] & 64 & 2.939 (0.633) & 3.036 (0.955) & $r_{rb}=0.108$ (s) & $W=928$ & .605 & .112 & \textbf{.011} \\
        Car following: minimum THW [\si{\second}] & 62 & 2.102 (0.362) & 2.103 (0.295) & $r_{rb}=0.113$ (s) & $W=866$ & .605 & .112 & \textbf{.010} \\
        \hline
    \end{tabular}
\end{table*}

\subsection{Awareness of Differences and Attribution to Gaze (RQ5)}
\label{sec:res_rq5}
Of 64 participants, 62 (96.9\,\%) noticed a difference between both systems. The \ac{RbL} function was recognized most often (37/64, 57.8\,\%), followed by acceleration adaptation (24/64, 37.5\,\%) and the lane change (23/64, 35.9\,\%). One driver identified the suppressed reaction at obstacles. Only three participants (4.7\,\%) explicitly attributed the lane-change function to gaze, and none did so for the other functions (Table~\ref{tab:aware}).

\section{Discussion}
\label{sec:discussion}

\subsection{Intended Vehicle Effects (RQ1)}
\label{sec:disc_rq1}
To address RQ1, the intended vehicle effects of the function package relative to the Baseline were examined as behavioral evidence of function operation. All five endpoints changed in the intended direction, providing evidence that the gaze-based functions affected vehicle behavior in real traffic.

The largest standardized contrasts were observed for lane changes and the delineator section, whereas the acceleration adaptations were smaller, particularly at roundabout exits. This may reflect the limited discriminative power of the rolling guiding-fixation share, a population-level indicator with small complexity effects~\cite{Koening_Variance_2026}. Moreover, the controller does not necessarily apply the maximum permitted acceleration, so changed limits may not translate proportionally into observed acceleration.

These findings extend gaze-based concepts derived from prior behavioral research to vehicle reactions in real traffic~\cite{Koening_FromIntention_2026,Mathiske_Intersections_2026,Koening_Complexity_2026,Koening_Variance_2026,Kunst_GazeDriving_2025}. Because each reaction could be triggered only by its specified gaze conditions, the endpoint differences provide evidence of function operation at the system level. The lane-change endpoint is likely conservative, as a non-zero Baseline proportion indicates that some drivers also applied steering torque before indicator onset. Overall, RQ1 shows that gaze-based functions produced their intended vehicle reactions in real traffic. However, individual reaction-intention matching remains a target for event-level validation.

\subsection{Natural Gaze Behavior (RQ2)}
\label{sec:disc_rq2}
No consistent condition-dependent shift was detected in the measured gaze features, and equivalence within the chosen margins was supported for most outcomes. Lane changes remain the least resolved context, as guiding fixation tended to be lower and the control-glance rate higher under the \ac{GBC}, without equivalence for either outcome. A change in preparatory visual checking therefore cannot be excluded. The tendency toward more control glances may reflect deliberate maneuver confirmation among drivers already familiar with BMW's mirror-glance confirmation for automated lane changes. Furthermore, steering toward the adjacent lane may have been perceived as a more direct intervention in vehicle motion than operating the turn signal, prompting additional visual checks before initiating the maneuver.

Guiding fixation served both as input to the acceleration adaptation and as an outcome. Its equivalence supports similarity of the aggregated input within the margins, but does not exclude changes in gaze timing or its relation to vehicle reactions. Two explanations for the broadly similar gaze outcomes are plausible. First, much of driving gaze is directed along the planned path, which continues to be monitored under automation~\cite{Lappi_GazeStrategies_2022,LandLee_WhereLookSteer_1994,Mole_ActiveGaze_2021}. Second, mirror glances and target-lane shifts are already part of maneuver preparation and serve as the lane-change trigger~\cite{Doshi_GazeDriverIntent_2009,Salvucci_LaneChangeTimeCourse_2002}.

Taken together, the intended vehicle effects and equivalence of most gaze outcomes support using existing driving-related gaze for vehicle adaptation while largely preserving measured gaze behavior within the chosen margins. This is consistent with the design rationale of using natural gaze as system input. The interpretation remains less conclusive for lane changes and outcomes without established equivalence.

\subsection{Driver Evaluation (RQ3)}
\label{sec:disc_rq3}
The \ac{GBC} was preferred by most drivers, and all seven global evaluation outcomes met non-inferiority. Trust, acceptance, and excitement also met equivalence within the chosen margins. Originality and novelty were rated higher under the \ac{GBC}, while the pragmatic composite and perceived safety showed neither a difference nor equivalence. Taken together, these findings indicate favorable comparative evaluation of the \ac{GBC}. The higher novelty ratings may partly reflect the new interaction pattern. The absence of further global differences may also reflect favorable Baseline ratings and limited room for improvement, as fully shared control was rated positively in earlier studies~\cite{Illgner_FSLC_2024,Koening_FSLC_2026}. Retrospective whole-drive ratings may also be less sensitive to functions that act only in short episodes.

The preference comparisons further favored the \ac{GBC} on all five items. After correction, it was selected significantly more often as involving driver intentions more, reacting faster to the environment, and adapting speed more frequently. This provides complementary evidence that drivers perceived greater intention involvement, a central aspect of cooperation at the planning layer~\cite{Hoc_HumanMachineCooperation_2000,Flemisch_HMode_2014}. Neither a difference nor equivalence was established for the perceived-cooperation constructs, and no association with function recognition was detected in the exploratory analysis. Thus, perceived driver involvement was favorable, but its correspondence with improved cooperation quality or accurate intention recognition remains open.

\subsection{Safety-Related Outcomes (RQ4)}
\label{sec:disc_rq4}
For RQ4, the gaze-based adaptations were evaluated against the Baseline, whose production vehicle was awarded the highest Euro NCAP safety rating~\cite{EuroNCAP_iX3_2026}. The safety surrogates met non-inferiority within the chosen margins in the observed uncritical traffic, providing initial support for the \ac{GBC} relative to the Baseline on these outcomes. Hard-braking rates were descriptively similar, although the 39 events preclude an inferential conclusion because the rate-ratio interval is compatible with both a halving and a doubling. Equivalence was not established for the surrogates, leaving smaller differences within the margins unresolved. The findings provide a basis for further safety investigation of gaze-based adaptations rather than a comprehensive safety assessment. This is particularly relevant to the obstacle reaction, which does not account for peripheral perception or establish hazard perception~\cite{Kunst_GazeDriving_2025}.

\subsection{Awareness and Attribution to Gaze (RQ5)}
\label{sec:awareness}
Nearly all drivers noticed a difference between the variants, whereas only three explicitly attributed the lane-change function to gaze and none attributed the other functions to gaze. This contrast suggests that differences between variants were noticed without the gaze dependency generally being identified, a pattern compatible with implicit interaction based on naturally occurring behavior~\cite{Schmidt_ImplicitHCI_2000}. The more salient acceleration and deceleration reactions were recognized more often than the suppressed obstacle reaction. Gaze was named only for lane changes, where the accompanying steering input may have made the interaction more explicit. Because neither the pre-drive information nor the questions mentioned gaze, these attributions reflect spontaneous statements rather than prompted explanations. From the driver's perspective, understanding when and why assistance adapts may be more relevant than identifying gaze as its technical input. The absence of explicit gaze attribution therefore does not by itself indicate a lack of understanding. It may even be advantageous, because drivers who are unaware of the gaze dependency have little reason to misuse gaze as an explicit control channel through strategic looking~\cite{Duchowski_GazeInteraction_2018}.

No dedicated \ac{HMI} feedback was provided, so vehicle motion supplied kinesthetic feedback without explicitly explaining the cause of each adaptation. Reactions that remain opaque may affect drivers' mental models, mode awareness, and trust calibration~\cite{Kraus_TrustCalibration_2020}. Whether drivers could infer the adaptations from vehicle motion and anticipate them sufficiently for mutual understanding at the planning layer remains open~\cite{Hoc_CommonFrameOfReference_2001}.

\subsection{Synthesis and Positioning of Gaze-Based Cooperation}
\label{sec:positioning}
Gaze-based cooperation is positioned here as an extension of explicit shared control rather than a replacement for pedal and steering inputs. Gaze provides information about attention and possible intention that can be used to adapt the automation's behavior at the planning layer~\cite{Hoc_HumanMachineCooperation_2000,Flemisch_HMode_2014}, so the intended contribution is situation- and intention-aware assistance rather than an additional deliberate control channel. This use of naturally occurring behavior corresponds to passive gaze interaction~\cite{Duchowski_GazeInteraction_2018} and implicit interaction~\cite{Schmidt_ImplicitHCI_2000}.

In real urban traffic, the intended vehicle effects, similarity of most aggregate gaze outcomes, non-inferior global ratings, and preference for the \ac{GBC} support the feasibility of adding gaze-based adaptations to an established shared-control system. No disadvantage was identified in global evaluation or safety-related outcomes within the chosen margins. The preference comparisons also indicate perceived greater involvement of driver intentions. Whether gaze offers advantages over map-, perception-, or driver-state-based triggers, or deliberate maneuver confirmation, remains to be established. The study thus provides real-traffic evidence of functional and favorably evaluated gaze-based adaptation, while direct evidence of improved cooperation quality or safety remains open.

For this feasible adaptation to provide a cooperative benefit, both the interpretation of driver behavior and the intelligibility of vehicle reactions matter. Looking does not necessarily imply intending, so inappropriate inferences may produce unexpected reactions. Conversely, learning the gaze dependency may encourage strategic looking and turn an implicit interaction into a deliberate command~\cite{Duchowski_GazeInteraction_2018}. The low attribution to gaze leaves open how well drivers can anticipate the reactions and develop mutual understanding~\cite{Hoc_CommonFrameOfReference_2001}. Gaze therefore offers a potential complement to explicit shared control, provided that situation-specific inference is reliable and the resulting assistance remains understandable to the driver.

\subsection{Limitations and Future Work}
\label{sec:limitations}
Several limitations constrain the interpretation of these findings and motivate three related directions for further research. First, \textit{cooperative benefit and mutual understanding} remain open questions, particularly at the level of individual events. The functions were bundled, including gaze-independent initial deceleration at \ac{RbL} intersections, and no activation logs or intention reference were available. Consequently, missed or false activations and accurate intention recognition could not be established, and the contribution of individual functions to overall driver ratings could not be isolated. Part of the preference for the \ac{GBC} may thus stem from the gaze-independent \ac{RbL} deceleration, the most frequently recognized function, or from the novelty of additional functions. Whether the gaze conditions were met could not be reliably determined for individual events using the available data. Tracking errors in the \ac{DMS} may also have affected both gaze-based control and gaze measurement, while retrospective whole-drive ratings could not capture event-specific perceived cooperation. Function-specific studies should therefore combine activation logs, independently validated gaze signals, an intention reference, and event-based ratings. Comparisons with non-gaze triggers and gaze-yoked reactions could clarify the added value of gaze. The effect of communicating the gaze dependency on mental models and trust calibration also remains to be examined~\cite{Kraus_TrustCalibration_2020}.

Second, \textit{long-term use and generalization} remain open questions. The study involved BMW employees, mostly with prior \ac{ADAS} experience, and used one vehicle implementation on one urban route in daytime conditions. The functions were tested only with fully shared control. Although order was balanced and period was modeled for RQ1, carryover could not be separated, and traffic, weather, and situation exposure were uncontrolled. Short exposure also prevented novelty from being distinguished from sustained effects. Perceptible differences between variants, the safety driver's presence, and the instruction to use \ac{ADAS} extensively may have influenced behavior or ratings. Repeated-exposure studies with more diverse drivers, vehicles, and conditions are needed, with safety-driver presence varied where feasible. Such studies should also address the incomplete \ac{UEQS} and assess event-specific experience rather than relying only on retrospective whole-drive ratings.

Finally, \textit{safety under critical conditions} remains an open question. The present findings apply to observed uncritical traffic, where rare events limited precision. Safety coverage was further restricted by capped roundabout \ac{PET} values, the lack of lane-change and \ac{RbL} surrogates, and the unevaluated retained obstacle reaction due to few samples per condition. The exploratory equivalence and non-inferiority margins also limit the strength of conclusions. Further validation should examine concealed hazards and gaze misinterpretation in controlled critical scenarios, complemented by greater field exposure to rare events and additional safety surrogates.

\section{Conclusion}
\label{sec:conclusion}
This real-traffic study with 64 drivers examined whether naturally occurring gaze can serve as a planning-layer input for cooperation between driver and a Level~2 \ac{ADAS} with fully shared control. The gaze-based functions produced their intended vehicle effects, which provides indirect evidence that the adaptations operated as designed. Measured gaze behavior showed no difference across most metrics between both \ac{ADAS} variants, with lane changes remaining unresolved. The \ac{GBC} was preferred by most drivers. Higher ratings were limited to originality and novelty, and improved perceived cooperation was not established. No disadvantage was identified in the examined safety-related outcomes in the observed uncritical traffic, but a safety benefit was not demonstrated. Finally, drivers noticed differences in vehicle behavior but rarely attributed them to gaze.

These findings suggest that naturally occurring gaze can complement explicit pedal and steering inputs as a cue for cooperation between driver and vehicle, without an additional deliberate action. Since Level~2 \ac{ADAS} still depend on driver supervision, cooperation based on behavior that drivers already exhibit may offer a promising alternative to punitive attention warnings for keeping drivers involved. Gaze should not, however, be treated as direct evidence of driver intention, and the effects of implicit reactions on anticipation, mutual understanding, and trust calibration remain open.

% This paper demonstrates in real traffic that naturally occurring gaze can serve as a cooperative input in human-centered \ac{ADAS}.
As the gaze-based adaptations were feasible and preferred by most drivers, they offer a promising step toward partially automated vehicles that cooperate with their drivers as a team. Gaze-based cooperation may thus contribute to more natural and potentially safer driver-vehicle interaction.

\section*{Acknowledgments}
In this paper generative artificial intelligence (GitHub Copilot, Claude Sonnet 5.5) was used for code generation, result summary, and manuscript editing. The authors reviewed and edited the content as needed and take full responsibility for the content of the published article.

\bibliographystyle{IEEEtran}
\bibliography{references_gaze}

\onecolumn
\setcounter{figure}{0}
\setcounter{table}{0}
\renewcommand{\thefigure}{S\arabic{figure}}
\renewcommand{\thetable}{S.\Roman{table}}

{\centering\large\bfseries Supplementary Material\par}
\vspace{1em}

\begin{table}[H]
    \centering
    \caption{Questions after the second drive.}
    \label{sup_tab:questions}
    \footnotesize
    \setlength{\tabcolsep}{3pt}
    \begin{tabular}{m{0.09\textwidth}m{0.41\textwidth}m{0.41\textwidth}}
        \hline
        \textbf{Type} & \textbf{German wording} & \textbf{English translation} \\
        \hline
        Closed \newline (yes/no) & Konnten Sie zwischen den beiden Hauptfahrten Unterschiede in der Fahrerassistenz feststellen? & Were you able to notice differences in the driver assistance between the two main drives? \\
        Closed \newline (drive 1/2) & In welcher Fahrt wurden Ihnen mehr Funktionen angeboten? & In which drive were more functions offered to you? \\
        Free text & Konnten Sie feststellen, welche zusätzlichen Funktionen Ihnen während der [Fahrt aus vorheriger Frage] angeboten wurden? & Were you able to determine which additional functions were offered to you during the [drive from the preceding question]? \\
        Closed \newline (drive 1/2) & In welcher Fahrt fühlte sich der Fahrstil der Fahrerassistenz natürlicher an? & In which drive did the driving style of the driver assistance feel more natural? \\
        Free text & Können Sie greifbar machen, was das System intuitiver/natürlicher machte? Nennen Sie uns gerne Ihre Ideen dazu. Sie können auch bestimmte Situationen aus der [Fahrt aus vorheriger Frage] erwähnen. & Can you make tangible what made the system more intuitive/natural? Feel free to share your ideas. You may also mention specific situations from the [drive from the preceding question]. \\
        Closed \newline (drive 1/2) & In welcher Fahrt reagierte das Fahrzeug früher auf Abstandsänderungen zum Fahrzeug vor Ihnen? & In which drive did the vehicle react earlier to changes in distance to the vehicle ahead of you? \\
        Free text & Wie könnte das Fahrzeug früher auf Abstandsänderungen zum Vorderfahrzeug reagieren können? Nennen Sie uns gerne Ihre Ideen dazu. Sie können auch bestimmte Situationen aus der [Fahrt aus vorheriger Frage] erwähnen. & How could the vehicle react earlier to changes in distance to the lead vehicle? Feel free to share your ideas. You may also mention specific situations from the [drive from the preceding question]. \\
        Closed \newline (drive 1/2) & In welcher Fahrt fühlten Sie sich und Ihre Wünsche/Absichten mehr in die Fahraufgabe eingebunden? & In which drive did you feel that you and your wishes/intentions were more involved in the driving task? \\
        Free text & Wie hat das Fahrzeug Sie eingebunden? Nennen Sie uns bitte Ihre Ideen dazu, wie Ihre Wünsche/Absichten während der [Fahrt aus vorheriger Frage] erkannt wurden. & How did the vehicle involve you? Please share your ideas on how your wishes/intentions were recognized during the [drive from the preceding question]. \\
        Closed \newline (drive 1/2) & In welcher Fahrt reagierte das Fahrzeug schneller auf das Umfeld? & In which drive did the vehicle react faster to the environment? \\
        Free text & Wie könnte das Fahrzeug schneller auf das Umfeld reagieren können? Nennen Sie uns gerne Ihre Ideen dazu. Sie können auch bestimmte Situationen aus der [Fahrt aus vorheriger Frage] erwähnen. & How could the vehicle react faster to the environment? Feel free to share your ideas. You may also mention specific situations from the [drive from the preceding question]. \\
        Closed \newline (drive 1/2) & In welcher Fahrt passte das Fahrzeug die Geschwindigkeit häufiger an die Fahrsituation an? & In which drive did the vehicle adapt its speed to the driving situation more often? \\
        Free text & Wie könnte das Fahrzeug die Geschwindigkeit besser angepasst haben? Nennen Sie uns gerne Ihre Ideen dazu. Sie können auch bestimmte Situationen aus der [Fahrt aus vorheriger Frage] erwähnen. & How could the vehicle have adapted its speed better? Feel free to share your ideas. You may also mention specific situations from the [drive from the preceding question]. \\
        Free text & Können Sie den Unterschied benennen? & Can you name the difference? \\
        Closed \newline (drive 1/2) & Welche der beiden Fahrerassistenz-Varianten, die Sie in den beiden Hauptfahrten heute gefahren sind, würden Sie insgesamt bevorzugen? & Which of the two driver assistance variants that you drove in the two main drives today would you prefer overall? \\
        \hline
    \end{tabular}
\end{table}

\begin{table}[H]
    \centering
    \caption{Hard-braking sensitivity analyses. Cohen's $g$ is calculated from the paired person-level indicator of at least one episode, with effect thresholds of .05, .15, and .25.}
    \label{sup_tab:hardbraking}
    \footnotesize
    \setlength{\tabcolsep}{4pt}
    \begin{tabular}{>{\centering\arraybackslash}m{0.12\textwidth}>{\centering\arraybackslash}m{0.09\textwidth}>{\centering\arraybackslash}m{0.13\textwidth}>{\centering\arraybackslash}m{0.13\textwidth}>{\centering\arraybackslash}m{0.16\textwidth}>{\centering\arraybackslash}m{0.11\textwidth}>{\centering\arraybackslash}m{0.10\textwidth}}
        \hline
        \textbf{Threshold [\si{\metre\per\second\squared}]} & \textbf{Traffic-light exclusion} & \textbf{\textit{M} (\textit{SD}) Baseline [events/100\,km]} & \textbf{\textit{M} (\textit{SD}) GBC [events/100\,km]} & \textbf{Rate ratio (GBC/Baseline) \newline[95\,\% CI]} & \textbf{Persons with episode \newline only GBC / only Baseline} & \textbf{Cohen's $g$} \\
        \hline
        $-3.0$ (primary) & Yes & 2.184 (4.079) & 2.300 (4.122) & 1.055 $[0.554, 2.010]$ & 12 / 11 & $+0.022$ (n) \\
        $-2.5$ & Yes & 7.340 (7.058) & 6.786 (6.977) & 0.925 $[0.662, 1.291]$ & 13 / 17 & $-0.067$ (s) \\
        $-3.5$ & Yes & 0.690 (2.163) & 1.150 (2.996) & 1.672 $[0.625, 4.471]$ & 8 / 5 & $+0.115$ (s) \\
        $-3.0$ & No & 7.587 (7.867) & 9.316 (9.204) & 1.231 $[0.862, 1.760]$ & 13 / 13 & 0.000 (n) \\
        $-2.5$ & No & 22.403 (12.564) & 22.428 (13.841) & 1.002 $[0.829, 1.213]$ & 1 / 6 & $-0.357$ (l) \\
        $-3.5$ & No & 3.447 (4.900) & 4.256 (5.377) & 1.231 $[0.768, 1.972]$ & 18 / 15 & $+0.045$ (n) \\
        \hline
    \end{tabular}
\end{table}

\begin{table}[H]
    \centering
    \caption{Sensitivity of the roundabout-ring PET to the cap. Passes without a conflicting ring vehicle (155 of 381) were assigned the cap. Person means were compared with paired $t$-tests and the share of passes with a conflicting vehicle with the Wilcoxon signed-rank test.}
    \label{sup_tab:pet}
    \footnotesize
    \setlength{\tabcolsep}{4pt}
    \begin{tabular}{m{0.28\textwidth}>{\centering\arraybackslash}m{0.10\textwidth}>{\centering\arraybackslash}m{0.08\textwidth}>{\centering\arraybackslash}m{0.10\textwidth}>{\centering\arraybackslash}m{0.10\textwidth}>{\centering\arraybackslash}m{0.16\textwidth}>{\centering\arraybackslash}m{0.06\textwidth}}
        \hline
        \textbf{Analysis} & \textbf{Passes at cap} & \textbf{Persons} & \textbf{\textit{M} Baseline} & \textbf{\textit{M} GBC} & \textbf{Difference \newline [95\,\% CI]} & \textbf{\textit{p}} \\
        \hline
        PET capped at 3\,s [s] & 199 & 64 & 1.875 & 1.848 & $-0.027$ $[-0.286, 0.231]$ & .832 \\
        PET capped at 5\,s [s] & 165 & 64 & 2.791 & 2.812 & 0.022 $[-0.401, 0.445]$ & .918 \\
        PET capped at 8\,s [s] & 155 & 64 & 3.985 & 4.108 & 0.122 $[-0.567, 0.812]$ & .724 \\
        PET capped at 15\,s (primary) [s] & 155 & 64 & 6.738 & 7.025 & 0.287 $[-1.077, 1.650]$ & .676 \\
        Share of passes with conflicting vehicle & -- & 64 & 0.607 & 0.583 & $-0.023$ & .734 \\
        PET, passes with conflicting vehicle only [s] & -- & 50 & 1.434 & 1.177 & $-0.257$ $[-0.746, 0.232]$ & .297 \\
        \hline
    \end{tabular}
\end{table}

\begin{table}[H]
    \centering
    \caption{Paired comparison of the HMII constructs.}
    \label{sup_tab:hmii}
    \small
    \setlength{\tabcolsep}{4pt}
    \begin{tabular}{m{0.32\textwidth}>{\centering\arraybackslash}m{0.13\textwidth}>{\centering\arraybackslash}m{0.13\textwidth}>{\centering\arraybackslash}m{0.10\textwidth}>{\centering\arraybackslash}m{0.09\textwidth}>{\centering\arraybackslash}m{0.10\textwidth}}
        \hline
        \textbf{Construct} & \textbf{\textit{M} (\textit{SD}) Baseline} & \textbf{\textit{M} (\textit{SD}) GBC} & \textbf{Test} & \textbf{\textit{p} (corr.)} & \textbf{TOST \textit{p} (corr.)} \\
        \hline
        Information certainty, human to system (driver knows system intentions) & 0.634 (0.561) & 0.681 (0.535) & paired $t$ & .678 & .108 \\
        Information certainty, system to human (system knows driver intentions) & 0.006 (0.736) & 0.106 (0.637) & paired $t$ & .470 & .157 \\
        Mutual dependence & 0.130 (0.909) & 0.253 (0.912) & paired $t$ & .470 & .101 \\
        Perceived conflict & $-0.772$ (0.666) & $-0.706$ (0.630) & Wilcoxon & .470 & .229 \\
        Perceived distribution of power & $-0.383$ (0.748) & $-0.387$ (0.766) & Wilcoxon & .856 & .101 \\
        \hline
    \end{tabular}
\end{table}

\begin{table}[H]
    \centering
    \caption{Exploratory analysis of the HMII constructs by function recognition.}
    \label{sup_tab:hmii_rec}
    \small
    \setlength{\tabcolsep}{4pt}
    \begin{tabular}{m{0.28\textwidth}>{\centering\arraybackslash}m{0.14\textwidth}>{\centering\arraybackslash}m{0.14\textwidth}>{\centering\arraybackslash}m{0.09\textwidth}>{\centering\arraybackslash}m{0.14\textwidth}>{\centering\arraybackslash}m{0.09\textwidth}}
        \hline
        \textbf{Construct} & \textbf{\textit{M} not recognized ($n=15$)} & \textbf{\textit{M} recognized ($n=49$)} & \textbf{\textit{p} (corr.)} & \textbf{Recognition $\times$ condition} & \textbf{Interaction \textit{p} (corr.)} \\
        \hline
        Information certainty, human to system & 0.720 & 0.639 & .824 & $-0.149$ & .179 \\
        Information certainty, system to human & 0.287 & $-0.014$ & .350 & $-0.196$ & .179 \\
        Mutual dependence & 0.239 & 0.177 & .824 & $-0.075$ & .450 \\
        Perceived conflict & $-0.767$ & $-0.731$ & .824 & $+0.149$ & .179 \\
        Perceived distribution of power & $-0.225$ & $-0.434$ & .693 & $-0.116$ & .347 \\
        \hline
    \end{tabular}
\end{table}

\begin{table}[H]
    \centering
    \caption{Five preference-related comparison questions after drive 2. Bold corrected $p$-values indicate $p<.05$. Valid $n$ excludes participants who gave no directional answer.}
    \label{tab:pref}
    \small
    \setlength{\tabcolsep}{4pt}
    \begin{tabular}{m{0.30\textwidth}rrrrr}
        \hline
        \textbf{Question} & \textbf{Baseline} & \textbf{GBC} & \textbf{Valid \textit{n}} & \textbf{\% GBC} & \textbf{\textit{p}} \\
        \hline
        More involvement of driver intentions & 7 & 27 & 34 & 79.4 & \textbf{.007} \\
        Faster reaction to the environment & 8 & 24 & 32 & 75.0 & \textbf{.017} \\
        More frequent speed adaptation & 12 & 32 & 44 & 72.7 & \textbf{.011} \\
        More natural driving style & 17 & 32 & 49 & 65.3 & .089 \\
        Earlier reaction to distance changes & 11 & 16 & 27 & 59.3 & .528 \\
        \hline
    \end{tabular}
\end{table}

\begin{table}[H]
    \centering
    \caption{Free-text coding ($n=64$).}
    \label{tab:aware}
    \small
    \begin{tabular}{lrrc}
        \hline
        \textbf{Statement} & \textbf{Count} & \textbf{Share} & \textbf{95\,\% CI} \\
        \hline
        Difference noticed & 62/64 & 96.9\,\% & [89.3, 99.1] \\
        Lane change: function recognized & 23/64 & 35.9\,\% & [25.3, 48.2] \\
        Lane change: gaze as cause & 3/64 & 4.7\,\% & [1.6, 12.9] \\
        Acceleration: function recognized & 24/64 & 37.5\,\% & [26.7, 49.7] \\
        Acceleration: gaze as cause & 0/64 & 0.0\,\% & [0.0, 5.7] \\
        Obstacles: function recognized & 1/64 & 1.6\,\% & [0.3, 8.3] \\
        Obstacles: gaze as cause & 0/64 & 0.0\,\% & [0.0, 5.7] \\
        \ac{RbL}: function recognized & 37/64 & 57.8\,\% & [45.6, 69.1] \\
        \ac{RbL}: gaze as cause & 0/64 & 0.0\,\% & [0.0, 5.7] \\
        \hline
    \end{tabular}
\end{table}

\begin{figure}[H]
    \centering
    \includegraphics[width=0.8\textwidth, height=0.85\textheight, keepaspectratio]{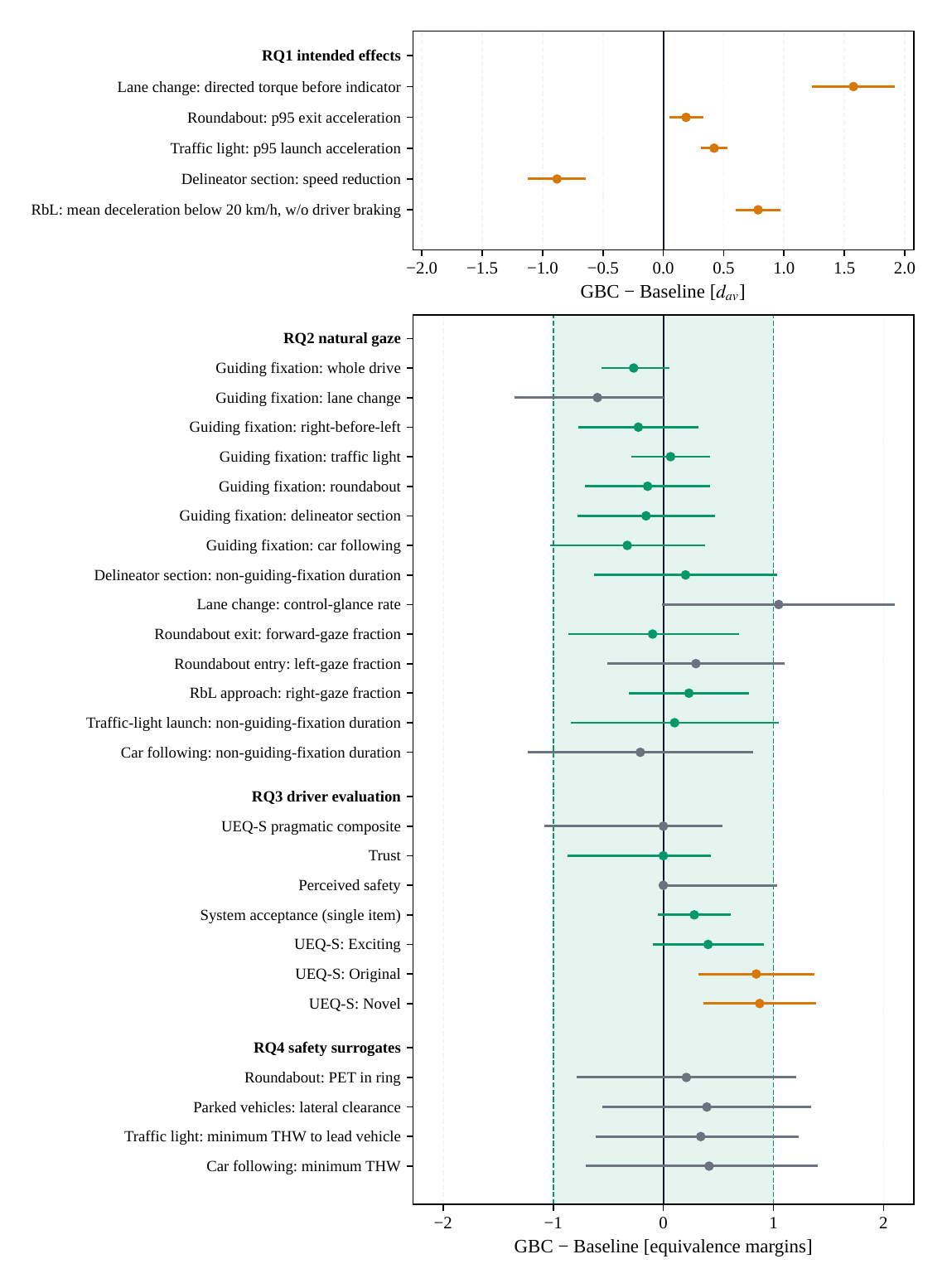}
    \caption{Paired contrasts (GBC minus Baseline) of Tables~\ref{tab:rq1}--\ref{tab:safety}. Top: RQ1 effects in units of $d_{av}$. Bottom: RQ2--RQ4 in units of the equivalence margin. Points: model contrast, mean, or pseudomedian. Bars: unadjusted 95\,\% CIs for estimation. Dashed lines: equivalence bounds. Equivalence is determined by TOST, not by the plotted CIs. Orange: corrected difference test $p<.05$, green: corrected \ac{TOST} $p<.05$, gray: neither.}
    \label{sup_fig:forest}
\end{figure}

\vfill

\end{document}